\documentclass[pdftex,twocolumn,epjc3,11pt,superscriptaddress,nofootinbib]{appolb}
\usepackage{amsmath,amssymb,graphicx,xcolor,hyperref,mathptmx,flushend,placeins,caption}
\usepackage{booktabs}
\RequirePackage[T1]{fontenc}
\usepackage[numbers,sort&compress]{natbib}

\newcommand{\Neff}{\Delta N_{\rm eff}}
\newcommand{\vp}{{v^{\prime}}}

\begin{document}

\title{Cosmological, Leptogenesis, and Collider Phases of the Neutrinophilic Two-Higgs-Doublet Model}

\author{J. Mtskerashvili \\ Tbilisi State University}

\date{1 December 2026}
\maketitle

\begin{abstract}
In this paper, we work in the framework where neutrinos are Dirac fermions whose masses arise from a second Higgs doublet with an induced vacuum expectation value ($\vp$). 
We map the full dial of the scalar masses $M = 100-1000$ GeV and find: 
(i) Planck excludes vacua below a few eV through late kinetic recoupling of $\nu_R$, except for $M \gtrsim1$ TeV;
(ii) the thermalized plateau sits at $\Neff\simeq 0.18-0.22$, above the value $0.14$ obtained for instantaneous decoupling with the ideal-gas entropy degrees of freedom $g_{*s}=106.75$, because kinetic decoupling completes only at $T\simeq M/10$ and the interacting equation of state keeps $g_{*s}$ below its ideal-gas value, which strengthens existing exclusion claims for the thermal Dirac-leptogenesis variants;
(iii) a ``triple point'' (a region where three independent probes overlap) at $\vp\sim 1$ MeV, $M\lesssim165$ GeV where our model is simultaneously Simons Observatory (SO)-visible ($\Neff \simeq 0.085$), displaced at colliders ($c\tau_{H^\pm}\simeq 1$ cm), and leptogenesis-protected ($>98\%$ asymmetry
survival at the benchmark point); and (iv) an irreducible mixing-induced decay channel that caps $c\tau_{H^\pm}$ at the cm scale, excluding heavy-stable-charged-particle signatures throughout. Combining SO with BBN determinations of $N_{\rm eff}$ disfavors the entire thermalized plateau at 95\% CL, leaving $\vp \gtrsim 0.4-1.4$ MeV (mass dependent) as the surviving vacuum range, exactly the triple-point region, where Drell-Yan pair production (identical at LO to left-smuon pairs) results in $\gtrsim10^4$ double displaced-vertex candidates at the HL-LHC before selection efficiencies.
\end{abstract}

\section{Introduction}\label{sec:intro}

The origin and nature of neutrino masses remain open. While Majorana masses with the Weinberg operator and its seesaw completions dominate the theoretical literature, the Dirac option is logically complete: it requires only gauge-singlet right-handed states $\nu_R$ and an exact (or extremely well-protected) lepton number. Its traditional cost is aesthetic, Yukawa couplings of order $10^{-13}$ if the Standard Model (SM) Higgs generates $m_\nu$. The neutrinophilic two-Higgs-doublet model ($\nu$2HDM) \cite{Wang:2006,GabrielNandi:2007,DavidsonLogan:2009} removes this cost by sourcing $m_\nu = y \vp/\sqrt{2}$ from a second doublet with an induced vacuum $\vp \ll v$, protected by a softly broken global $U(1)$ that simultaneously forbids the Majorana mass term.

Two observations motivate this work. First, the Dirac option carries a quantitative naturalness advantage that is rarely stated: the type-I seesaw, with neutrino Yukawa coupling $y_\nu$ and heavy Majorana mass $M_R$, feeds the Higgs mass-parameter correction $\delta\mu^2\sim y_\nu^2 M_R^2/(4\pi^2)$, bounding $M_R\lesssim10^{7}$ GeV \cite{Vissani:1997,CFV:2015,FPS:2013}, in tension with the $M_R \gtrsim 10^{9}$ GeV of vanilla thermal leptogenesis \cite{DavidsonIbarra:2002}; the pure-Dirac $\nu$2HDM introduces no heavy threshold beyond $\delta\mu^2\sim\lambda_3 M^2/(16\pi^2)$, where $\lambda_3$ is the $\Phi_1$--$\Phi_2$ portal quartic coupling and $M$ the heavy-scalar mass (both defined in Sec.~\ref{sec:model}), with $M$ at the collider scale. Second, the phenomenology of the model is controlled by a single dial, $\vp$, whose extremes are studied, the eV vacuum with $\mathcal{O}(1)$ Yukawas and signatures \cite{DavidsonLogan:2010,Machado:2015,Bertuzzo:2015} (lepton-flavor violation, LFV, is negligible in the MeV regime studied here, Sec.~\ref{sec:collider}), and the keV vacuum realizing purely thermal Dirac leptogenesis \cite{LiLi:2020,LiLi:2021,LiLi:2022}, but whose intermediate MeV-GeV range, where the Yukawa is electron-like or smaller, has not been systematically mapped. Adjacent recent work considers displaced heavy neutral leptons in the \emph{seesaw} variant of the $\nu$THDM ~\cite{HabaTsumura:2011,DisplacedHNL:2024,DisplacedHNL:2026}; in the pure-Dirac model studied here there are no heavy neutral leptons, and the long-lived object is the charged scalar itself. A keyword survey of the neutrinophilic and 2HDM long-lived-particle literature finds displaced signatures studied in the seesaw variant (long-lived HNLs) \cite{DisplacedHNL:2024,DisplacedHNL:2026}, light-scalar lifetime frontiers of generic 2HDMs, and lifetime-based signatures in inert-doublet and type-III constructions; to the best of our knowledge, no prior work maps the pure-Dirac charged-scalar lifetime across the $(\vp,M)$ plane.

Cosmology provides the sharpest indirect probe. Thermalized $\nu_R$ contribute to the effective number of neutrino species, quantified by $\Neff$ (defined in Sec.~\ref{sec:cosmo}), with existing analyses of the Dirac case in effective-interaction and model frameworks \cite{AbazajianHeeck:2019,LRX:2020,LRX:2021,Adshead:2020,LiLi:2022}. We solve the Boltzmann evolution across the entire dial, including the low-$\vp$ regime where scalar-mediated four-fermion interactions rekindle kinetic coupling of $\nu_R$ down to QCD-era temperatures, and we calibrate the freeze-in tail against the exact kernel of Ref. \cite{LiLi:2022}. Combined with flavored washout integrals for the Dirac-leptogenesis asymmetry and the lifetime map of the charged scalar, this yields the global phase structure summarized in Fig.~\ref{fig:phasemap}.

A word on terminology: by ``triple point'' we mean, by loose analogy with the thermodynamic point where three phases coexist (no thermodynamic meaning is intended), the region of the $(\vp,M)$ plane where three independent probes are simultaneously active: (i) $\nu_R$ contributes $\Neff \geq 0.06,$ visible to the Simons Observatory (SO); (ii) $c\tau_{H^\pm}>1$ mm, giving displaced vertices at the LHC; (iii) the stored asymmetry survives washout, with surviving fraction $S_3\geq 0.5$ in the $\nu_3$ channel (defined in Sec.~\ref{sec:lepto}). The benchmark point of Table \ref{tab:bench} lies well inside it, with $S_3=0.98$.

The paper is organized as follows. Section~\ref{sec:model} defines the model and conventions. Section~\ref{sec:cosmo} presents the $\Neff$ computation, Sec.~\ref{sec:lepto} the leptogenesis survival analysis, and Sec.~\ref{sec:collider} the collider phases. Results are collected in Sec.~\ref{sec:results}; we conclude in Sec.~\ref{sec:conclusions}. Derivations and numerical methods are relegated to Appendices~\ref{app:boltz}-\ref{app:widths}.

\section{Model and conventions}\label{sec:model}

We extend the SM by a second scalar doublet $\Phi_2$ (hypercharge $+1/2$) and three right-handed singlets $\nu_{Ri}$. A global $U(1)$ under which $\nu_R$ and $\Phi_2$ carry charge $+1$ (SM fields neutral) allows

\begin{equation}
-\mathcal{L}_\nu=Y_{ij}\,\bar L_i \tilde\Phi_2 \nu_{Rj}+{\rm h.c.},
\label{eq:yukawa}
\end{equation}

where $L_i$ are the SM lepton doublets, $\tilde\Phi_2=i\sigma_2\Phi_2^*$, and $Y_{ij}$ is a $3\times3$ Yukawa matrix. The symmetry forbids both $\bar L \tilde\Phi_1 \nu_R$ (with $\Phi_1$ the SM-like doublet, $\langle\Phi_1\rangle\simeq v/\sqrt2$) and the Majorana mass $\overline{\nu_R^c}\nu_R$ \cite{DavidsonLogan:2009}. The scalar potential is
\begin{align}
V ={}& m_{11}^2\,\Phi_1^\dagger\Phi_1+M_\Phi^2\,\Phi_2^\dagger\Phi_2-\big(\mu_{12}^2\,\Phi_1^\dagger\Phi_2+{\rm h.c.}\big)\nonumber\\
&+\tfrac{\lambda_1}{2}(\Phi_1^\dagger\Phi_1)^2+\tfrac{\lambda_2}{2}(\Phi_2^\dagger\Phi_2)^2\nonumber\\
&+\lambda_3(\Phi_1^\dagger\Phi_1)(\Phi_2^\dagger\Phi_2)+\lambda_4(\Phi_1^\dagger\Phi_2)(\Phi_2^\dagger\Phi_1),
\label{eq:potential}
\end{align}
which is $U(1)$-symmetric up to the soft term $\mu_{12}^2 \Phi_1^\dagger\Phi_2$. Here $M_\Phi$ is the mass parameter of $\Phi_2$, and $\lambda_3$ and $\lambda_4$ are the quartic couplings between the two doublets. The $U(1)$ forbids the quartic $\lambda_5(\Phi_1^\dagger\Phi_2)^2$, so that $\lambda_{345}\equiv\lambda_3+\lambda_4+\lambda_5=\lambda_3+\lambda_4$. The soft term induces a vacuum expectation value $\langle\Phi_2\rangle=\vp/\sqrt2$ (with $v\simeq246$ GeV the electroweak vev):

\begin{equation}
\vp \;=\; \frac{\mu_{12}^2\, v}{M_\Phi^2 + \tfrac{1}{2}\lambda_{345} v^2}
\;\equiv\; \frac{\mu_{12}^2\, v}{M^2},
\qquad v \simeq 246~{\rm GeV},
\label{eq:vev}
\end{equation}

technically natural in the 't Hooft sense and radiatively stable \cite{Morozumi:2011}. The softly broken $U(1)$ renders the neutral states degenerate, $m_H \simeq m_A \simeq M$ with $M^2=M_\Phi^2+\tfrac12\lambda_{345}v^2$, while $m_{H^\pm}^2=M_\Phi^2+\tfrac12\lambda_3v^2$. The charged--neutral splitting $\Delta M\equiv m_{H^\pm}-M\simeq-\lambda_4v^2/(4M)$ is therefore controlled by the quartic $\lambda_4$ alone; electroweak precision favors small splittings \cite{Machado:2015}. Neutrino masses are $m_i=y_i\vp/\sqrt{2}$, where $y_i$ are the singular values of $Y$, and $\sum_j |Y_{ij}|^2= 2 m_i^2/\vp{}^2$ in the neutrino mass basis ($i=1,2,3$) after rotating by the PMNS matrix $U$. Unless stated we use normal ordering (NO) with $m_1=0$, $\Sigma m_i^2= 2.57\times10^{-3}\,{\rm eV}^2$. Charged-sector diagonalization leaves the physical $H^\pm$ with an irreducible additive mixture $\sin\beta \simeq \vp/v$ of the SM doublet, where the mixing angle is defined by $\tan\beta\equiv\vp/v$ (App.~\ref{app:widths}). This mixing is the origin of the mixing-induced decays of Sec.~\ref{sec:collider}: its partial width $\Gamma_{\rm mix}$ is that of $H^\pm\to f\bar f'$ (charged leptons and quarks) through SM Yukawa couplings suppressed by $\vp/v$, to be compared with the direct width $\Gamma_\nu$ of $H^\pm\to\ell\nu_R$. For inverted ordering (IO, $\Sigma m_i^2$ doubled) all $\Neff$ values scale up by $2.0$ and the washout boundary of each flavor, which scales as $\vp\propto m_i$ (Sec.~\ref{sec:lepto}), shifts according to the corresponding mass eigenvalues; for $m_1 = 0.02$ eV (NO), $\Neff$ grows by $1.5$ and a $\nu_1$ equilibration line appears near $0.14$ MeV. Boundaries below are for NO with $m_1=0$.

\section{$\Neff$ across the dial}\label{sec:cosmo}

The scalars are gauge-thermalized; $\nu_R$ are populated through their decays, $\Gamma_{S\to \bar L \nu_R} = \tfrac{M}{16\pi}\sum_{ij}|Y_{ij}|^2$ per scalar degree of freedom ($g_S=4$), and kept in kinetic contact at low temperatures by scalar-mediated four-fermion scattering of effective strength $G' = \sum|Y|^2/(2\sqrt{2}M^2)$. We evolve the total $\nu_R$ energy density with the momentum-averaged Boltzmann equation

\begin{equation}
\dot\rho_R + 4H\rho_R = \big[C_{\rm dec}(T) + C_{2\leftrightarrow2}(T)\big]
\Big(1 - \tfrac{\rho_R}{\rho_R^{\rm eq}}\Big),
\label{eq:boltz}
\end{equation}

with collision terms, calibrations, and the hybrid quasi-static numerical scheme detailed in Appendix~\ref{app:boltz}. The decay kernel is normalized to the exact freeze-in integral of Ref. \cite{LiLi:2022} (Appendix~\ref{app:kernel}); the scattering rate is calibrated to reproduce SM neutrino decoupling. The result is $\Neff = \rho_R/\rho_{\nu_L}^{(1)}$ evaluated at $T=0.5$ MeV. Here $H$ is the Hubble rate, $\rho_R$ ($\rho_R^{\rm eq}$) the actual (equilibrium) $\nu_R$ energy density, and $\rho_{\nu_L}^{(1)}$ the energy density of a single thermal SM neutrino species, so that $\Neff$ counts the $\nu_R$ contribution in units of one neutrino species. Throughout, $g_{*\rho}$ and $g_{*s}$ are the effective numbers of relativistic degrees of freedom in the energy and entropy density ($g_{*s}=106.75$ for the ideal-gas SM above the electroweak scale).

\begin{figure}[!htbp]
\centering
\includegraphics[width=0.8\columnwidth]{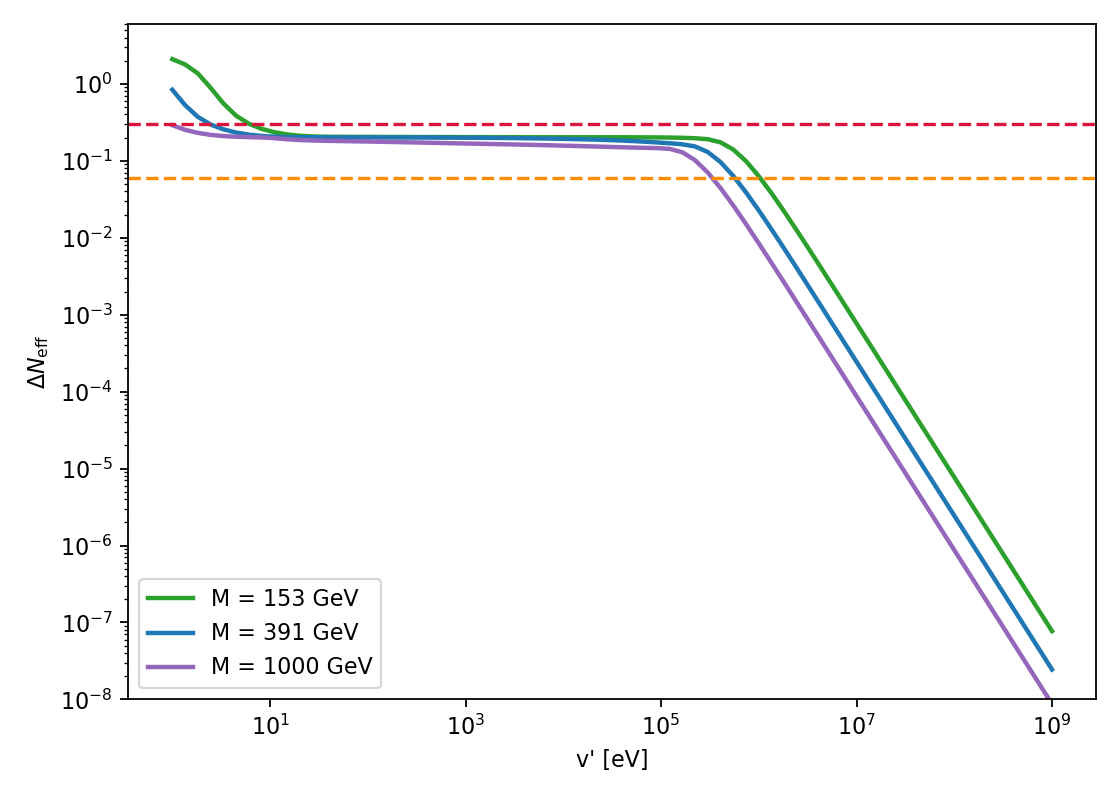} 
\caption{$\Neff(\vp)$ for $M=153$, $391$ and $1000$ GeV (green, blue, purple). Red dashed line: Planck 95\% bound, $\Neff=0.225$. Orange dashed line: SO sensitivity, $\Neff=0.06$. The low-$\vp$ rise is the kinetically recoupled regime, the flat part is the thermalized plateau, and the $\vp^{-2}$ fall-off at large $\vp$ is the freeze-in tail.}
\label{fig:dneff}
\end{figure}

Three regimes emerge (Fig.~\ref{fig:dneff}): a low-$\vp$ region where $G'$-scattering delays kinetic decoupling into the QCD era, driving $\Neff \to \mathcal{O}(1)$ and yielding a Planck exclusion \cite{Planck:2018} $\vp \lesssim (1-10)$ eV that weakens with $M$ and disappears for $M\gtrsim1$ TeV; a plateau $\Neff \simeq 0.18-0.22$, characteristically \emph{above} the value $3\,(10.75/106.75)^{4/3}=0.14$ for two compounding reasons: inverse decays maintain energy exchange until $T \simeq M/10$, and the interacting equation of state (EOS) \cite{SaikawaShirai:2018} keeps $g_{*s}\simeq 88-100$ there, below the ideal-gas count; and a freeze-in tail $\Neff \propto \vp^{-2}$ matching Ref. \cite{LiLi:2022} Eq.(23). The plateau refinement raises the two-flavor floor of purely thermal Dirac leptogenesis case~(ii) of Ref. \cite{LiLi:2022} from $0.094$ to $\simeq 0.12$, strengthening its exclusion by Big-Bang nucleosynthesis (BBN) and next-generation cosmic-microwave-background (CMB) data \cite{Fields:2020}, with SO being taken to reach $\Neff=0.06~(95\%)$  \cite{SO:2019}.

The plateau is confirmed by a momentum-resolved cross-check: evolving modes $E=xT$ with the closed-form gain kernel $dR/dE = (g_S\Gamma M T/2\pi^2)\, e^{-(E+M^2/4E)/T}$ and the detailed-balance absorption rate $\Gamma_{\rm abs}(E)\propto (\Gamma M T/E^2)\, e^{-M^2/4ET}$, soft modes decouple at $T\simeq M/7$ and hard modes at $M/20$, but the energy-weighted sum reproduces the averaged treatment to $0.5\%$ ($0.176$ vs $0.177$ at the $10$ keV benchmark). Treating the observational constraints as Gaussian likelihoods (95\% one-sided): Planck alone \cite{Planck:2018} gives $\Neff<0.225$ and therefore excludes only the low-$\vp$ recoupled region; the combined CMB+BBN+$Y_p$+D determination (using the primordial helium mass fraction $Y_p$ and the deuterium abundance D) \cite{Fields:2020} gives $\Neff<0.051$ and disfavors the \emph{entire} plateau, requiring $\vp > 1.44\,(0.78)\,[0.38]$ MeV at $M=100\,(289)\,[1000]$ GeV on the interacting EOS; SPT-3G \cite{SPT3G:2014} will independently probe a comparable range. The low-$\vp$ Planck boundary sits at $11\,(4)\,[1]$ eV; at $M\simeq1$ TeV the excluded region is borderline ($\Neff^{\rm peak}\approx0.30$) and sensitive to the EOS near the QCD crossover. The dial is thus pincered from below by BBN-era cosmology and from above by the vanishing tail.

\section{Survival of a Dirac-leptogenesis asymmetry}\label{sec:lepto}

Dirac leptogenesis \cite{DLRW:2000,MurayamaPierce:2002} stores equal and opposite asymmetries in $\nu_R$ and the left-handed sector; sphalerons process only the latter, so the mechanism survives if left-right equilibration is incomplete at sphaleron freeze-out, $T_{\rm sph}=131.7$ GeV \cite{DOnofrio:2014}. Rather than a threshold condition we compute per-flavor washout integrals (Appendix~\ref{app:washout}) 

\begin{equation} S_i =\exp\Big[-\int_0^{z_{\rm sph}} dz\; c_w\, \frac{\Gamma_i}{H(M)}\,z^3 K_1(z)\Big],\quad z=\tfrac{M}{T},
\label{eq:washout}
\end{equation}

where $S_i$ is the fraction of the asymmetry in flavor $i$ ($i=1,2,3$ labels the neutrino mass eigenstates; $S_3$ refers to $i=3$) that survives until sphaleron freeze-out, $z=M/T$, $\Gamma_i=(M/16\pi)\sum_j|Y_{ij}|^2=Mm_i^2/(8\pi\vp{}^2)$ is the scalar decay width into flavor $i$, $H(M)$ is the Hubble rate at $T=M$, $K_1$ is the modified Bessel function of the second kind, and $c_w$ is an $\mathcal{O}(1)$ washout normalization ($c_w=1/4$ in App.~\ref{app:washout}). The upper limit $z_{\rm sph}=M/T_{\rm sph}$ provides automatic relief for $M\lesssim 3T_{\rm sph}$. The 50\%-survival contour for $\nu_3$ tracks $\vp \simeq0.2-0.4$ MeV across the scanned $M$ range and reconciles with the hard threshold Eq.~(6) of Ref. \cite{LiLi:2022} once their $\Gamma<3H$, channel-summed convention is mapped to ours (a factor $\sqrt{6}$ in $\vp$). For $\vp\gtrsim 1$ MeV all three flavors retain $>95\%$ of the stored asymmetry. The CP-violating source is not constructed here; realizations exist in Refs. \cite{LiLi:2020,LiLi:2021,HabaSeto:2011}. We deliberately scope this work as a \emph{survival} analysis: given any primordial lepton asymmetry $Y_{\Delta L}\equiv(n_L-n_{\bar L})/s$ (with $s$ the entropy density) from a UV source, the fraction reaching the sphalerons is $S_i$, and successful baryogenesis requires $Y_{\Delta L} \gtrsim Y_B^{\rm obs}/(c_{\rm sph} \bar S)$, where $Y_B^{\rm obs}\simeq8.7\times10^{-11}$ is the observed baryon asymmetry, $\bar S$ the flavor-averaged survival fraction, and $c_{\rm sph}\simeq 0.35$ the sphaleron conversion factor from the left-handed lepton asymmetry to the baryon asymmetry. The dominant systematic is the washout normalization: varying $c_w\in[0.1,1]$ moves the $\nu_3$ 50\%-survival contour over $0.24-0.77$ MeV at $M=400$ GeV ($0.12-0.38$ MeV at $M=110$ GeV), a factor-$\sqrt{10}$ band that does not affect the qualitative phase structure.

\section{Charged-scalar lifetime phases}\label{sec:collider}

The $H^\pm$ width receives three contributions (Appendix~\ref{app:widths}): the direct channel $H^\pm\to\ell\nu_R$, $\Gamma_\nu= 2\Sigma m_i^2 M/(16\pi \vp{}^2)$; the mixing-induced channel $H^\pm\to f\bar f'$ through the SM-doublet admixture $\sin\beta\simeq\vp/v$, $\Gamma_{\rm mix} = (\vp/v^2)^2 (M/16\pi)\, \mathcal{S}_f$, where $\mathcal{S}_f\equiv 2m_\tau^2+2m_\mu^2+6m_c^2+6m_t^2(1-m_t^2/M^2)^2\theta_{tb}$ sums the $\mu\nu$, $\tau\nu$, $cs$ and, for $M>m_t$ ($\theta_{tb}=1$), $tb$ final states; and, for a charged--neutral splitting $\Delta M\equiv m_{H^\pm}-m_{H,A}>0$ (Sec.~\ref{sec:model}), cascade decays $H^\pm\to(H,A)W^*$ through an off-shell $W$. Writing $\Gamma_\nu=a/\vp{}^2$ and $\Gamma_{\rm mix}=b\,\vp{}^2$, the opposite $\vp$-scalings produce a lifetime maximum at $\vp{}^*=(a/b)^{1/4}=(2\Sigma m_i^2v^4/\mathcal{S}_f)^{1/4}$ (for $M=110$ GeV, $\vp{}^*\simeq1.2$ MeV and $c\tau_{\max}\simeq1.3$ cm): for $M>m_t$ the $tb$ channel caps $c\tau \lesssim 30~\mu$m (prompt), while for $M \simeq 100-165$ GeV a displaced-vertex island opens, $c\tau = 1~{\rm mm}-1.4~{\rm cm}$ for $\vp \simeq 0.3-6$ MeV, with $H,A \to \nu\bar\nu$ invisible at comparable lifetimes. Because $\sin\beta = \vp/v$ is fixed by the mass mechanism, the mixing channel is irreducible: \emph{heavy stable charged particle signatures do not occur anywhere on the dial}. In the large-$\vp$ window the model appears as a fermiophobic heavy 2HDM with effective $\tan\beta_{\rm eff} \equiv v/\vp \sim 10^{3-4}$ (the inverse of the $\tan\beta=\vp/v$ of Sec.~\ref{sec:model}), pair-produced by Drell-Yan with prompt $tb$ decays. No dedicated $\nu$2HDM charged-scalar search exists \cite{Machado:2015}. At LO the $H^+H^-$ Drell-Yan cross section equals left-smuon pair production exactly, the $Z$ couplings coincide in magnitude, $|T_3 - s_W^2 Q| = |1/2-s_W^2|$ ($T_3$ and $Q$ being the weak isospin and electric charge, and $s_W=\sin\theta_W$), so the NLO+NLL values of the LHC SUSY cross-section working group apply directly  \cite{LHCSUSYWG_slepton:2026}. 

For the triple-point benchmark (Table~\ref{tab:bench}) $M \simeq 110$ GeV, the pair-production cross-section is interpolated to be $\sigma(pp \to H^+H^-) \simeq 160~\text{fb}$ at 13~TeV (from the left-handed smuon table, which gives $267.9~\text{fb}$ at $100$ GeV and $140.6~\text{fb}$ at $120$ GeV). At $3~\text{ab}^{-1}$, this yields $\simeq 4.8 \times 10^5$ raw $H^+H^-$ pairs before acceptance and efficiency. At the triple point ($M \simeq 110$ GeV, $c\tau \simeq 1.2$ cm, boosted decay lengths of $\mathcal{O}(\text{cm})$), an $\mathcal{O}(100)~\text{fb}$-class cross-section yields $\gtrsim 10^4$ double displaced-vertex candidates before selection efficiency; sensitivity will be background- and efficiency-limited rather than statistics-limited. The cascade channel $H^\pm\to(H,A)W^*$, with exact coefficient $G_F^2\Delta M^5/(30\pi^3)$ per leptonic channel (App.~\ref{app:widths}), caps lifetimes at $278\,(21.6)\,[0.67]$ mm for $\Delta M = 0.3\,(0.5)\,[1.0]$ GeV: the displaced island survives for $\Delta M \lesssim 0.7-0.8$ GeV, and the radiatively natural splitting $\Delta M \sim 0.1$ GeV caps lifetimes only at $\sim0.5$ m, leaving the island fully intact.

\begin{table}[!htbp]
\caption{Benchmark points (normal ordering, $m_1=0$).}
\centering
\begin{tabular*}{\textwidth}{@{\extracolsep{\fill}}lccccc}
\hline\hline
 & $\vp$ & $M$ [GeV] & $\Neff$ & $c\tau_{H^\pm}$ & $S_{3}$ \\
\hline
plateau      & 10 keV  & 400 & 0.187 & 0.48 $\mu$m & 0 \\
SO edge      & 0.72 MeV & 278 & 0.060 & 3.7 $\mu$m & 0.86 \\
triple point & 1 MeV   & 110 & 0.085 & 1.20 cm & 0.98 \\
quiet window & 24 MeV  & 400 & $4.5\times10^{-5}$ & 1.4 nm & 1 \\
\hline\hline
\end{tabular*}
\label{tab:bench}
\end{table}

\emph{Lepton-flavor violation.} The charged-lepton couplings of $H^\pm$ are flavor-diagonal, so LFV arises only through the $\nu_R$ loop. With $YY^\dagger=(2/\vp{}^2)\,U\,\text{diag}(m_i^2)\,U^\dagger$ ($U$ the PMNS matrix), one has $|(YY^\dagger)_{e\mu}|\sim 5\times 10^{-4}\,\text{eV}^2/\vp{}^2$ for NO, $m_1=0$. Then
\begin{equation}
{\rm BR}(\mu\to e\gamma)\simeq\frac{\alpha_\text{em}}{768\pi}\frac{|(YY^\dagger)_{e\mu}|^2}{G_F^2 M^4}\sim 10^{-35}\bigg( \frac{1\,\text{MeV}}{\vp}\bigg)^4\bigg(\frac{110\,\text{GeV}}{M}\bigg)^4
\end{equation}
where $\alpha_{\rm em}$ is the fine-structure constant and $G_F$ the Fermi constant. This holds up to an $\mathcal{O}(1)$ factor and is about 22 orders of magnitude below the MEG II limit $3.1\times 10 ^{-13}$ \cite{Afanaciev_et_al:2024}. The bound is only reached for $\vp\lesssim 3\,\text{eV}\,(110\,\text{GeV}/M)$, which Planck already excludes (Table \ref{tab:bound}). $\mu\to 3e$, $\mu$--$e$ conversion and $\tau$ decays scale the same way and are weaker. LFV is therefore irrelevant for $\vp \gtrsim 1$ keV.

\section{Results}\label{sec:results}

\begin{figure}[!htbp]
\centering
\includegraphics[width=0.85\columnwidth]{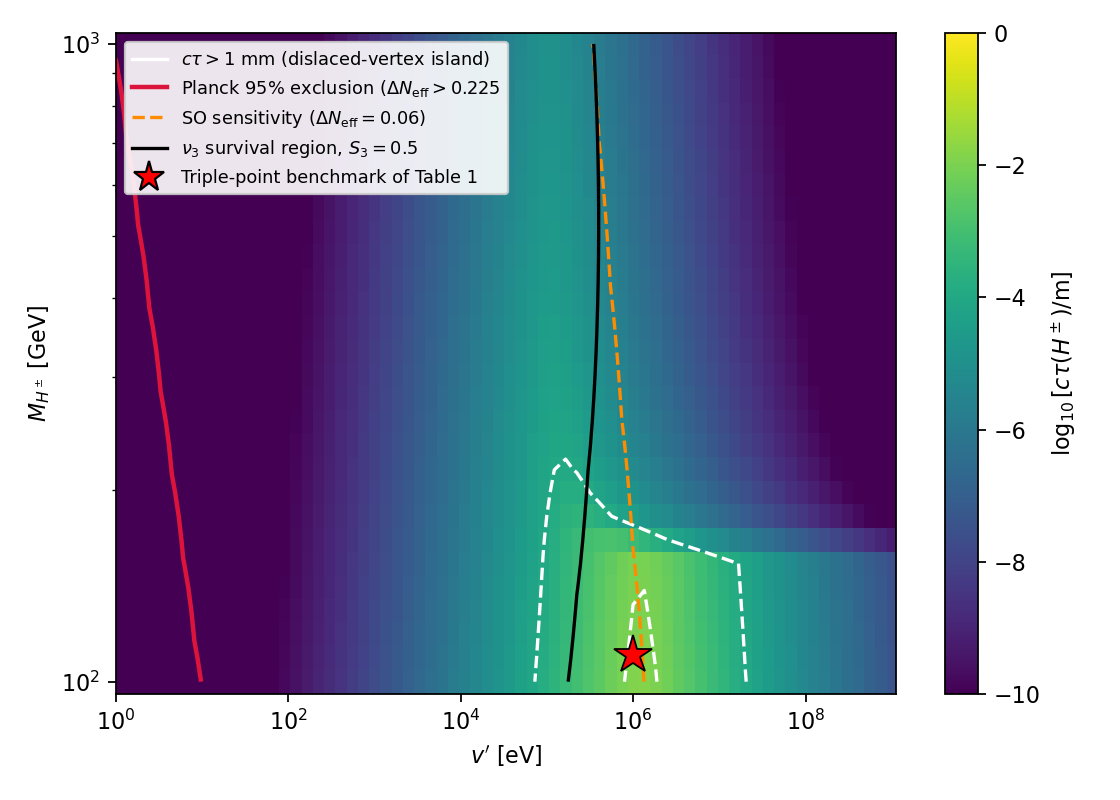} 
\caption{Global phase map in the $(\vp,M_{H^\pm})$ plane. Colour: $\log_{10}[c\tau(H^\pm)/{\rm m}]$ from $\Gamma_\nu+\Gamma_{\rm mix}$ (App.~\ref{app:widths}); cascade decays are not included (for $\Delta M\simeq0.1$ GeV they cap $c\tau$ only at $\sim0.5$ m, Sec.~\ref{sec:collider}). Red solid: Planck 95\% exclusion ($\Neff>0.225$), excluded to the left. Orange dashed: SO sensitivity ($\Neff=0.06$), SO-visible to the left. Black solid: $\nu_3$ survival $S_3=0.5$ ($c_w=1/4$); more than half of the stored asymmetry survives to the right. White dashed: $c\tau=1$ mm (displaced-vertex island); the inner closed contour is its cm-scale core. Star: triple-point benchmark of Table~\ref{tab:bench}. The colour step near $M\simeq m_t$ is the opening of the $tb$ channel.}
\label{fig:phasemap}
\end{figure}

Figure~\ref{fig:phasemap} summarizes the global phase structure. Reading it from left to right at fixed $M$: for $\vp\lesssim 1$--$10$ eV, scalar-mediated scattering keeps $\nu_R$ in kinetic equilibrium into the QCD era and $\Neff$ exceeds the Planck bound (red line; Table~\ref{tab:bound}, column 2). Between this line and $\vp\sim0.4$--$1.4$ MeV the model sits on the $\Neff\simeq0.18$--$0.22$ plateau, which the combined CMB+BBN determination disfavors (column 3). The orange dashed line marks $\Neff=0.06$; the model is SO-visible to its left (column 4). Washout of the stored asymmetry is significant to the left of the black line ($S_3<0.5$, column 6). The charged-scalar lifetime (colour) is controlled by $\Gamma_\nu\propto\vp^{-2}$ at small $\vp$ and by $\Gamma_{\rm mix}\propto\vp^{2}$ at large $\vp$, so $c\tau$ is maximal at $\vp^*\simeq1$ MeV, where it reaches $\sim1$ cm for $M\lesssim165$ GeV (white dashed contours). For $M\gtrsim m_t$ the $tb$ channel opens and $c\tau$ drops to the prompt regime, which produces the sharp colour step in the figure.

The triple-point region of Sec.~\ref{sec:intro} is the overlap of three areas: the inside of the white contour ($c\tau>1$ mm), the area to the left of the orange line ($\Neff\geq0.06$), and the area to the right of the black line ($S_3\geq0.5$). At $M=100$ GeV this is $0.30\lesssim\vp\lesssim1.30$ MeV (Table~\ref{tab:bound}); the star marks the benchmark of Table~\ref{tab:bench}. At this mass the SO-visible window abuts the combined CMB+BBN lower bound ($1.44$ MeV).

The global boundaries extracted from the calibrated scan are collected in Table~\ref{tab:bound}. On the SO boundary itself, the charged scalar is displaced at the cm scale for $M\lesssim165$ GeV ($c\tau = 8.5-13.7$ mm with $S_3 = 0.96-0.99$), realizing the triple point defined in Sec.~\ref{sec:intro}.

\begin{table}[!htbp]
\caption{Regime boundaries vs.\ $M$ (normal ordering, $m_1=0$), computed on
the interacting EOS \cite{SaikawaShirai:2018}: Planck-excluded vacuum, the
CMB+BBN+$Y_p$+D 95\% lower bound, SO reach (SO-visible for $\vp$ below the quoted value), plateau height, $\nu_3$
50\%-survival contour ($c_w$ band in text), and the long-lived-particle (LLP) displaced-vertex island
($c\tau>1$ mm). $^{*}$Borderline, EOS-sensitive near the QCD crossover.
Systematics: crossover band of the EOS, $c_w\in[0.1,1]$, $+9\%$ kernel
correction; see appendices.}
\centering
\begin{tabular*}{\textwidth}{@{\extracolsep{\fill}}ccccccc}
\hline\hline
$M$ & Planck & BBN-comb. & SO & plat. & $S_3{=}0.5$ & LLP island \\
GeV & $\vp<$[eV] & $\vp>$[MeV] & $\vp<$[MeV] & $\Neff$ & [MeV] & $\vp$ [MeV] \\
\hline
100  & 11.4 & 1.44 & 1.30 & 0.222 & 0.18 & 0.30--6.06 \\
289  &  4.1 & 0.78 & 0.70 & 0.200 & 0.35 & -- \\
1000 &  1.2$^{*}$ & 0.38 & 0.34 & 0.181 & 0.35 & -- \\
\hline\hline
\end{tabular*}
\label{tab:bound}
\end{table}

\FloatBarrier

\section{Conclusions}\label{sec:conclusions}

The $\nu$2HDM vacuum is a single dial connecting cosmology, baryogenesis, and collider lifetimes. Its most testable corner is not either studied extreme but the MeV vacuum, where SO sensitivity, cm-scale displaced vertices, and protected Dirac leptogenesis coincide. The combined-likelihood analysis sharpens this into a prediction: with the CMB+BBN determination disfavoring the entire thermalized plateau, the surviving vacuum range for sub-TeV scalars is $\vp\simeq0.4-30$ MeV (lower edge $0.38-1.44$ MeV with $M$, on the interacting EOS) before the model becomes cosmologically and collider invisible, and its lower, favored edge is exactly where SPT-3G, SO, and HL-LHC displaced-vertex searches all have reach within thedecade. Either the model reveals itself there, or it retreats into the quiet window where only conventional heavy-scalar searches remain.

\appendix
\section{Boltzmann formalism and numerical scheme}\label{app:boltz}
With Maxwell-Boltzmann statistics for the scalars,$n_S^{\rm eq} = g_S M^2 T K_2(x)/(2\pi^2)$, $\rho_S^{\rm eq} = g_S M^2 T [3TK_2(x)+MK_1(x)]/(2\pi^2)$, $x=M/T$, with $K_{1,2}$ the modified Bessel functions of the second kind, the decaycollision term is

\begin{equation}
C_{\rm dec} = \kappa_{\rm dec}\,\Gamma_{S\to\bar L\nu_R}\,
\frac{K_1(x)}{K_2(x)}\, n_S^{\rm eq}\,
\frac{\rho_S^{\rm eq}}{2 n_S^{\rm eq}},
\end{equation}

i.e.\ (decay rate density with time dilation) $\times$ (mean energy deposited per decay), with $\kappa_{\rm dec}=1/1.83$ fixed by matching the exact freeze-in integral (Appendix~\ref{app:kernel}); in the thermalized regime thiscalibration shifts $\ln T_{\rm dec}$ by only $\simeq0.6$, a $<2\%$ plateau effect. The scattering term is $C_{2\leftrightarrow2} = \kappa\, G'^2 T^5 \rho_R^{\rm eq}$ with $\kappa=1.20$ fixed by requiring SM-strength interactions ($G'\to G_F$) to decouple at $T=1.4$ MeV; the same test forced to remain coupled reproduces $\Neff\to3.000$. Numerically we evolve the comoving ratio $r \equiv (\rho_R/\rho_R^{\rm eq})\, g_{*s}^{-4/3}$, exactly constant after decoupling, in $\ln T$ with Jacobian $dt/d\ln T=-[1+\tfrac13 d\ln g_{*s}/d\ln T]/H$; because the equilibrium attractor cannot be tracked to relative precision $H/\Gamma$ by any explicit error control, the strongly coupled region ($\Gamma/H>10^2$) is treated quasi-statically, $r = g_{*s}^{-4/3}$, with ODE handoff at its lower edge. $g_{*s}(T)$ is the tabulated interacting equation of state of Ref. \cite{SaikawaShirai:2018} (ancillary \texttt{standardmodel2018.dat}, $10^4$ points), whose $g_{*\rho}/g_{*s}$ ratio stays within $1\%$ above the MeV scale, justifying $g_{*\rho}\simeq g_{*s}$ inside $H$. The comoving ratio is evaluated at $T_{\rm end}=2$ MeV, above electron-mass effects in the EOS, and far below every decoupling in the model, which sidesteps $e^\pm$-annihilation bookkeeping the momentum-averaged formalism does not resolve.

\section{Exact freeze-in kernel and calibration}\label{app:kernel}

For pure freeze-in the energy yield integrates analytically \cite{LiLi:2022}, with $N_{\nu_R}$ the number of populated right-handed neutrino species and $m_\nu$ the mass of the neutrino being populated:
\begin{align}
\Neff^{\rm FI} &\simeq 7.345\times10^{-3}\, N_{\nu_R}
\Big(\tfrac{m_\nu}{0.01\,{\rm eV}}\Big)^2
\Big(\tfrac{100\,{\rm GeV}}{M}\Big)
\Big(\tfrac{500\,{\rm keV}}{\vp}\Big)^2 .
\end{align}
Our mean-energy kernel reproduces the $\vp^{-2}$, $M^{-1}$, and $m_\nu^2$ scalings but overshoots the normalization by a uniform $1.83$; we therefore set $\kappa_{\rm dec}=1/1.83$, after which the deep tail agrees with the exact kernel to $<1\%$ on an ideal-gas EOS. On the interacting EOS the tail exceeds Eq.~(23)-with-$g_{*s}=106.75$ by$\simeq(106.75/g_{*s}(T\sim M))^{4/3}\approx1.09$: a $+9\%$ interacting-EOS correction to the ideal-gas freeze-in kernel of Ref. \cite{LiLi:2022}, not a calibration drift.

\section{Washout kernel}
\label{app:washout}

Inverse-decay washout of an asymmetry stored in the decay products of a heavy species follows the standard form \cite{Buchmuller:2004}, where $Y_\Delta$ is the stored asymmetry normalized to the entropy density, $W(z)$ the washout rate, and the remaining symbols are as in Eq.~\eqref{eq:washout}:

\begin{equation*}
\frac{dY_\Delta}{dz} = -W(z)\,Y_\Delta,
\qquad
W(z) = c_w \frac{\Gamma_i}{H(M)}\, z^3 K_1(z),
\end{equation*}

with $c_w = 1/4$. This normalization is fixed by matching to the standard inverse-decay rate in the relativistic limit: since $K_1(z) \to 2/z$ for $z \ll 1$, we recover $W(z) \to \frac{1}{2}\Gamma_i/H(z)$, where $H(z) = H(M)/z^2$ in the radiation-dominated era. Possible \(\mathcal{O}(1)\) shifts from this model's charge and degeneracy factors are covered by varying $c_w \in [0.1, 1]$, which moves the $S_3 = 0.5$ contour by a factor $\simeq \sqrt{10}$ (quoted in the text) without altering the phase structure. Cutting the integral at $z_{\mathrm{sph}}$ implements sphaleron freeze-out; for $M \lesssim 3T_{\mathrm{sph}}$, most washout postdates it, and survival is automatic.

\section{Widths and charged-sector mixing}\label{app:widths}

Diagonalizing the charged mass matrix leaves $H^+ = -\sin\beta\,\phi_1^+ + \cos\beta\,\phi_2^+$, where $\phi_{1,2}^+$ are the charged components of $\Phi_{1,2}$ and $\tan\beta = \vp/v$, so $H^\pm$ inherits SM Yukawas suppressed by $\vp/v$:

\begin{align}
\Gamma_\nu &= \frac{M}{16\pi}\frac{2\Sigma m_i^2}{\vp{}^2},\\
\Gamma_{\rm mix} &= \frac{M}{16\pi}\frac{\vp{}^2}{v^4}
\Big[2m_\tau^2 + 2m_\mu^2 + 6 m_c^2 + 6 m_t^2\big(1-\tfrac{m_t^2}{M^2}\big)^2
\theta_{tb}\Big],
\end{align}

where $m_\tau$, $m_\mu$, $m_c$, $m_t$ are the tau, muon, charm and top masses, $\theta_{tb}\equiv\theta(M-m_t)$ is the step function that opens the $tb$ channel, and the quark masses are $\overline{\rm MS}$ masses run to $\mu=M$ at one loop, $m_b(400~{\rm GeV})=2.58$ GeV, $m_c(400~{\rm GeV})=0.60$ GeV; the residual $m_t$ scheme choice shifts $c\tau$ by $\simeq3\%$. Cascades $H^\pm(P) \to S^0(k)\,\ell(p_1)\,\nu(p_2)$, with $S^0=H,A$ and $P,k,p_1,p_2$ the four-momenta, proceed through the $(g/2)(P+k)^\mu$ derivative vertex ($g$ being the $SU(2)_L$ gauge coupling) and the off-shell $W$, giving $\mathcal{M} = G_F\,(P+k)^\mu\,\bar u\gamma_\mu(1-\gamma_5)v$ and $|\mathcal{M}|^2 = 8G_F^2[2(Q\cdot p_1)(Q\cdot p_2) - Q^2(p_1\cdot p_2)]$ with $Q=P+k$. In the $\Delta M\ll M$ limit the phase-space reduction yields the closed form $\Gamma = G_F^2\Delta M^5/(30\pi^3)$ per massless leptonic channel (the angular correlation $1+\cos\theta_{12}$, with $\theta_{12}$ the angle between $\ell$ and $\nu$, integrates to its isotropic value). This is confirmed by an exact Dalitz integration validated against muon decay to $0.25\%$: the numeric-to-closed-form ratio is $0.999\,(0.988)\,[0.962]$ at $\Delta M = 0.2\,(1.0)\,[3.0]$ GeV, the deviations being the physical finite-$\Delta M$ corrections.


\begin{thebibliography}{99}
\bibitem{Wang:2006} F.~Wang, W.~Wang, J.~M.~Yang, ``Split two-Higgs-doublet model and neutrino condensation,'' EPL \textbf{76}, 388 (2006), doi:10.1209/epl/i2006-10293-3, hep-ph/0601018.

\bibitem{GabrielNandi:2007} S.~Gabriel, S.~Nandi, ``A new two Higgs doublet model,'' Phys.\ Lett.\ B \textbf{655}, 141 (2007), doi:10.1016/j.physletb.2007.04.062, hep-ph/0610253.

\bibitem{DavidsonLogan:2009} S.~M.~Davidson, H.~E.~Logan, ``Dirac neutrinos from a second Higgs doublet,'' Phys.\ Rev.\ D \textbf{80}, 095008 (2009), doi:10.1103/PhysRevD.80.095008, arXiv:0906.3335.

\bibitem{Vissani:1997} F.~Vissani, ``Do experiments suggest a hierarchy problem?,'' Phys.\ Rev.\ D \textbf{57}, 7027 (1998), doi:10.1103/PhysRevD.57.7027, hep-ph/9709409.

\bibitem{CFV:2015} J.~D.~Clarke, R.~Foot, R.~R.~Volkas, ``Electroweak naturalness in the three-flavor type I seesaw model and implications for leptogenesis,'' Phys.\ Rev.\ D \textbf{91}, 073009 (2015), doi:10.1103/PhysRevD.91.073009, arXiv:1502.01352.

\bibitem{FPS:2013} M.~Farina, D.~Pappadopulo, A.~Strumia, ``A modified naturalness principle and its experimental tests,'' JHEP \textbf{08}, 022 (2013), doi:10.1007/JHEP08(2013)022, arXiv:1303.7244.

\bibitem{DavidsonIbarra:2002} S.~Davidson, A.~Ibarra, ``A lower bound on the right-handed neutrino mass from leptogenesis,'' Phys.\ Lett.\ B \textbf{535}, 25 (2002), doi:10.1016/S0370-2693(02)01735-5, hep-ph/0202239.

\bibitem{DavidsonLogan:2010} S.~M.~Davidson, H.~E.~Logan, ``LHC phenomenology of a two-Higgs-doublet neutrino mass model,'' Phys.\ Rev.\ D \textbf{82}, 115031 (2010), doi:10.1103/PhysRevD.82.115031, arXiv:1009.4413.

\bibitem{Machado:2015} P.~A.~N.~Machado, Y.~F.~Perez, O.~Sumensari, Z.~Tabrizi, R.~Z.~Funchal, ``On the viability of minimal neutrinophilic two-Higgs-doublet models,'' JHEP \textbf{12}, 160 (2015), doi:10.1007/JHEP12(2015)160, arXiv:1507.07550.

\bibitem{Bertuzzo:2015} E.~Bertuzzo, Y.~F.~Perez G., O.~Sumensari, R.~Zukanovich Funchal, ``Limits on neutrinophilic two-Higgs-doublet models from flavor physics,'' JHEP \textbf{01}, 018 (2016), doi:10.1007/JHEP01(2016)018, arXiv:1510.04284.

\bibitem{LiLi:2020} S.-P.~Li, X.-Q.~Li, X.-S.~Yan, Y.-D.~Yang, ``Dirac leptogenesis in neutrinophilic Higgs model,'' Eur.\ Phys.\ J.\ C \textbf{80}, 1122 (2020), doi:10.1140/epjc/s10052-020-08665-4, arXiv:2005.02927.

\bibitem{LiLi:2021} S.-P.~Li, X.-Q.~Li, X.-S.~Yan, Y.-D.~Yang, ``Dirac leptogenesis in a neutrinophilic two Higgs doublet model,'' Phys.\ Rev.\ D \textbf{104}, 115014 (2021), doi:10.1103/PhysRevD.104.115014, arXiv:2105.01317.

\bibitem{LiLi:2022} S.-P.~Li, X.-Q.~Li, X.-S.~Yan, Y.-D.~Yang, ``Dirac neutrinophilic two-Higgs-doublet model: A comprehensive study on cosmology, leptogenesis, and collider,'' Chin.\ Phys.\ C \textbf{47}, 043109 (2023), doi:10.1088/1674-1137/acb6d5, arXiv:2202.10250.

\bibitem{HabaTsumura:2011} N.~Haba, K.~Tsumura, ``\(\nu\)-two Higgs doublet model and its collider phenomenology,'' JHEP \textbf{06}, 068 (2011), doi:10.1007/JHEP06(2011)068, arXiv:1105.1409.

\bibitem{DisplacedHNL:2024} F.-X.~Yang, F.-L.~Shao, Z.-L. Han, Y.~Jin, H.~Li, ``Displaced Heavy Neutral Lepton from New Higgs Doublet,'' arXiv:2406.16269 [hep-ph] (2024).

\bibitem{DisplacedHNL:2026} N.~Okada, P.~Sanyal, R. -K Verma, ``Signatures of Long-Lived Heavy Neutral Leptons from Neutrinophilic Charged Higgs Pair Production at the LHC,'' arXiv:2604.00866 [hep-ph] (2026).

\bibitem{AbazajianHeeck:2019} K.~N.~Abazajian, J.~Heeck, ``Observing Dirac neutrinos in the cosmic microwave background,'' Phys.\ Rev.\ D \textbf{100}, 075027 (2019), doi:10.1103/PhysRevD.100.075027, arXiv:1908.03286.

\bibitem{LRX:2020} X. Luo, W.~Rodejohann, X.-J. Xu, ``Dirac neutrinos and \(N_{\rm eff}\),'' JCAP \textbf{06}, 058 (2020), doi:10.1088/1475-7516/2020/06/058, arXiv:2005.01629.

\bibitem{LRX:2021} X.~Luo, W.~Rodejohann, X.-J.~Xu, ``Dirac neutrinos and \(N_{\rm eff}\) II: the freeze-in case,'' JCAP \textbf{03}, 082 (2021), doi:10.1088/1475-7516/2021/03/082, arXiv:2011.13059.

\bibitem{Adshead:2020} P.~Adshead, Y.~Cui, A.~J.~Long, M.~Shamma, ``Unraveling the Dirac neutrino with cosmological and terrestrial detectors,'' Phys.\ Lett.\ B \textbf{823}, 136736 (2021), doi:10.1016/j.physletb.2021.136736, arXiv:2009.07852.

\bibitem{Planck:2018} N.~Aghanim et al.\ (Planck), ``Planck 2018 results. VI. Cosmological parameters,'' Astron.\ Astrophys.\ \textbf{641}, A6 (2020), doi:10.1051/0004-6361/201833910, arXiv:1807.06209.

\bibitem{Fields:2020} B.~D.~Fields, K.~A.~Olive, T.-H.~Yeh, C.~Young, ``Big-Bang nucleosynthesis after Planck,'' JCAP \textbf{03}, 010 (2020), doi:10.1088/1475-7516/2020/03/010, arXiv:1912.01132.

\bibitem{SO:2019} J. ~Aguirre et al.\ (Simons Observatory), "The Simons Observatory: Science goals and forecasts," JCAP 02 (2019) 056, arXiv:1808.7445 [astro-ph.CO].

\bibitem{SPT3G:2014} B.~A.~Benson et al.\ (SPT-3G), ``SPT-3G: A Next-Generation Cosmic Microwave Background Polarization Experiment on the South Pole Telescope,'' Proc.\ SPIE \textbf{9153}, 91531P (2014), doi:10.1117/12.2057305, arXiv:1407.2973.

\bibitem{DLRW:2000} K.~Dick, M.~Lindner, M.~Ratz, D.~Wright, ``Leptogenesis with Dirac neutrinos,'' Phys.\ Rev.\ Lett.\ \textbf{84}, 4039 (2000), doi:10.1103/PhysRevLett.84.4039, hep-ph/9907562.

\bibitem{MurayamaPierce:2002} H.~Murayama, A.~Pierce, ``Realistic Dirac leptogenesis,'' Phys.\ Rev.\ Lett.\ \textbf{89}, 271601 (2002), doi:10.1103/PhysRevLett.89.271601, hep-ph/0206177.

\bibitem{DOnofrio:2014} M.~D'Onofrio, K.~Rummukainen, A.~Tranberg, ``Sphaleron Rate in the Minimal Standard Model,'' Phys.\ Rev.\ Lett.\ \textbf{113}, 141602 (2014), doi:10.1103/PhysRevLett.113.141602, arXiv:1404.3565.

\bibitem{HabaSeto:2011} N.~Haba, O.~Seto, ``Dirac leptogenesis in a neutrinophilic Higgs model,'' arXiv:1102.2889 [hep-ph] (2011).

\bibitem{Morozumi:2011} T.~Morozumi, H.~Takata, K.~Tamai, ``Radiative correction to the vacuum expectation value of the second Higgs doublet in the neutrinophilic two Higgs doublet model,'' arXiv:1107.1026 [hep-ph] (2011).

\bibitem{SaikawaShirai:2018} K.~Saikawa, S.~Shirai, ``Precise calculation of the relic density of dark matter in the presence of QCD effects,'' JCAP \textbf{05}, 035 (2018), doi:10.1088/1475-7516/2018/05/035, arXiv:1803.01038.

\bibitem{Buchmuller:2004} W.~Buchm\"uller, P.~Di Bari, M.~Pl\"umacher, ``Leptogenesis for pedestrians,'' Annals Phys.\ \textbf{315}, 305 (2005), doi:10.1016/j.aop.2004.02.003, hep-ph/0401240.

\bibitem{LHCSUSYWG_slepton:2026} LHC SUSY Cross Section Working Group, ``Slepton pair production at 13 TeV,'' \url{https://twiki.cern.ch/twiki/bin/view/LHCPhysics/SUSYCrossSections13TeVslepslep} (2026).

\bibitem{Afanaciev_et_al:2024} Afanaciev, K., Baldini, A. M., Ban, S., Baranov, V., Benmansour, H., Biasotti, M., et al. (2024). ``A search for $\mu^+\to e^+\gamma$ with the first dataset of the MEG II experiment.'' European Physical Journal C, \textbf{84(3)}, 216, Springer. https://doi.org/10.1140/epjc/s10052-024-12416-2


\end{thebibliography}
\end{document}